\documentclass[prl,twocolumn,reprint,amsfonts,amssymb,amsmath,floatfix,tightenlines,superscriptaddress]{revtex4-2}

\usepackage{graphicx}
\usepackage{dcolumn}
\usepackage[colorlinks=true,linkcolor=blue,anchorcolor=red,citecolor=blue,urlcolor=blue]{hyperref}
\usepackage[capitalize]{cleveref}
\usepackage{epsfig}
\usepackage{physics}
\usepackage{tikz}
\usepackage{bm}

\newcommand{\kv}{\mathbf k}

\newcommand{\q}{\mathbf q}
\newcommand{\qt}{\frac{\mathbf q}{2}}
\begin{document}

\title{Flat-Band-Assisted Nematic Superconductivity\texorpdfstring{\\}{ }in the Repulsive Kagome Hubbard Model}
\author{Pengyi Chen}
\affiliation{Hefei National Research Center for Physical Sciences at the Microscale and School of Physical Sciences, University of Science and Technology of China, Hefei, Anhui 230026, China}
\affiliation{Shanghai Research Center for Quantum Science and CAS Center for Excellence in Quantum Information and Quantum Physics, University of Science and Technology of China, Shanghai 201315, China}
\affiliation{Hefei National Laboratory, University of Science and Technology of China, Hefei 230088, China}

\author{Kaichao Zhang}
\affiliation{Hefei National Research Center for Physical Sciences at the Microscale and School of Physical Sciences, University of Science and Technology of China, Hefei, Anhui 230026, China}
\affiliation{Shanghai Research Center for Quantum Science and CAS Center for Excellence in Quantum Information and Quantum Physics, University of Science and Technology of China, Shanghai 201315, China}
\affiliation{Hefei National Laboratory, University of Science and Technology of China, Hefei 230088, China}

\author{Junru Wu}
\affiliation{Hefei National Research Center for Physical Sciences at the Microscale and School of Physical Sciences, University of Science and Technology of China, Hefei, Anhui 230026, China}
\affiliation{Shanghai Research Center for Quantum Science and CAS Center for Excellence in Quantum Information and Quantum Physics, University of Science and Technology of China, Shanghai 201315, China}
\affiliation{Hefei National Laboratory, University of Science and Technology of China, Hefei 230088, China}

\author{Lin Sun}
\affiliation{Shanghai Research Center for Quantum Science and CAS Center for Excellence in Quantum Information and Quantum Physics, University of Science and Technology of China, Shanghai 201315, China}
\affiliation{Hefei National Laboratory, University of Science and Technology of China, Hefei 230088, China}

\author{Chuping Li}
\affiliation{Hefei National Research Center for Physical Sciences at the Microscale and School of Physical Sciences, University of Science and Technology of China, Hefei, Anhui 230026, China}
\affiliation{Shanghai Research Center for Quantum Science and CAS Center for Excellence in Quantum Information and Quantum Physics, University of Science and Technology of China, Shanghai 201315, China}
\affiliation{Hefei National Laboratory, University of Science and Technology of China, Hefei 230088, China}

\author{Yuxuan Wu}
 \affiliation{Hefei National Research Center for Physical Sciences at the Microscale and School of Physical Sciences, University 
   of Science and Technology of China, Hefei, Anhui 230026, China}
 \affiliation{Shanghai Research Center for Quantum Science and CAS Center for Excellence in Quantum Information and Quantum Physics, 
 University of Science and Technology of China, Shanghai 201315, China}
 \affiliation{Hefei National Laboratory, University of
  Science and Technology of China, Hefei 230088, China}

 \author{Dingli Yuan}
 \affiliation{Hefei National Research Center for Physical Sciences at the Microscale and School of Physical Sciences, University 
   of Science and Technology of China, Hefei, Anhui 230026, China}
 \affiliation{Shanghai Research Center for Quantum Science and CAS Center for Excellence in Quantum Information and Quantum Physics, 
 University of Science and Technology of China, Shanghai 201315, China}
 \affiliation{Hefei National Laboratory, University of
  Science and Technology of China, Hefei 230088, China}
 \author{Qijin Chen}
 \email[Corresponding author: ]{qjc@ustc.edu.cn}
 \affiliation{Hefei National Research Center for Physical Sciences at the Microscale and School of Physical Sciences, University 
   of Science and Technology of China, Hefei, Anhui 230026, China}
 \affiliation{Shanghai Research Center for Quantum Science and CAS Center for Excellence in Quantum Information and Quantum Physics, 
 University of Science and Technology of China, Shanghai 201315, China}
 \affiliation{Hefei National Laboratory, University of
  Science and Technology of China, Hefei 230088, China}

\date{\today}

\begin{abstract}
We study the repulsive kagome Hubbard model away from the upper van Hove singularity (vHs), where sublattice interference is less effective at suppressing scattering driven by the onsite repulsion $U$.
Spin and charge fluctuations induce a nearest-neighbor attraction.
The leading pairing instability is extended $s$ wave below the upper vHs and $d$ wave ($E_2$) above it.
As the superconducting gap grows, interband pairing with the unoccupied flat band near $\Gamma$ can outweigh the advantage of chiral $d+id$ pairing at the Fermi surface.
Mean-field theory then favors real $d_{x^2-y^2}$ pairing, which reduces sixfold symmetry to twofold, consistent with experiment.
Using pair fluctuation theory, we compute the Berezinskii--Kosterlitz--Thouless transition temperature for extended $s$ and real $d$ waves and find substantial geometric and interband contributions to the superfluid density.
\end{abstract}

\maketitle

\paragraph{Introduction.}The kagome metals $\mathrm{AV_3Sb_5}$ ($A=\mathrm{K,Rb,Cs}$) host flat bands, Dirac points, and van Hove singularities (vHs)~\cite{Ortiz-1,Ortiz-2,Ortiz-3,Lei,zhao_cascade_2021}. The symmetry of their superconducting (SC) order parameter remains unsettled.
In $\mathrm{CsV_3Sb_5}$, penetration-depth measurements support two nodeless gaps, one isotropic and one anisotropic~\cite{roppongi_bulk_2023}. Angle-resolved photoemission spectroscopy (ARPES) reveals strong gap anisotropy on one Fermi sheet but does not rule out nodes~\cite{mine_observation_2025}.
Transport measurements also reveal twofold anisotropy in the SC state~\cite{xiang_twofold_2021,wang_two-fold_2024}.
Several pairing channels compete near van Hove filling~\cite{wu_RPA_2021,romer_RPA_2022}. Around Dirac filling, quantum Monte Carlo calculations favor $d$-wave pairing for hole doping and extended $s$-wave pairing for electron doping~\cite{wen_DQMCsym_2022}. What favors a state that breaks sixfold rotational symmetry remains unclear.
\par Near the upper vHs, sublattice interference suppresses scattering between distinct saddle points mediated by the onsite Coulomb repulsion~\cite{Kiesel_interf_2012,wu_interf_2023}. ARPES measurements have revealed multiple van Hove singularities near the Fermi level, some of which lie below it~\cite{Liu_CDWR_2021,Lan_vhs_2026}. Chemical doping and atomic substitution can further tune the electronic structure of $\mathrm{AV_3Sb_5}$~\cite{Oey_2dome_2022,xie_conventional_2024,liu_enhancement_2024}.
\par In this paper, we study the repulsive Hubbard model on the kagome lattice with the chemical potential away from the upper vHs to search for a rotational-symmetry-breaking superconducting state. We first perform the random phase approximation (RPA) and obtain an effective attraction. This attraction is strongly peaked on nearest-neighbor (NN) bonds. Therefore, 
we use the NN truncation to study the SC pairing instability and pair fluctuations.
For the zero-temperature mean-field energy comparison, we also retain the onsite and bond interactions through fourth-nearest neighbors (4NN).
For the fillings considered, the leading pairing irrep is $A_1$ below the upper vHs ($\mu<0$) and $E_2$ above it. At $\mu=0.6t$, interband pairing involving the flat band favors real $d_{x^2-y^2}$ pairing at the larger $U$ studied, reducing sixfold rotational symmetry to twofold. 
We then use pair fluctuation theory to calculate the transition temperature in the prescribed extended $s$-wave and real $d_{x^2-y^2}$ channels.

\paragraph{Random phase approximation.}We start from the repulsive Hubbard Hamiltonian on the kagome lattice:
\begin{equation}
    H=-t\sum_{<ij>,\sigma} (c^{\dag}_{i\sigma}c_{j\sigma}+\mathrm{h.c.})+U\sum_{i} \hat n_{i\uparrow}\hat n_{i\downarrow},
\end{equation}
where $c_{i\sigma}$ annihilates a spin-$\sigma$ electron at site $i$ and $\hat n_{i\sigma}=c^\dag_{i\sigma}c_{i\sigma}$. The site index $i$ specifies both the unit cell and the sublattice.

\begin{figure*}[!htbp]
\centerline{\includegraphics[clip,width=\textwidth]{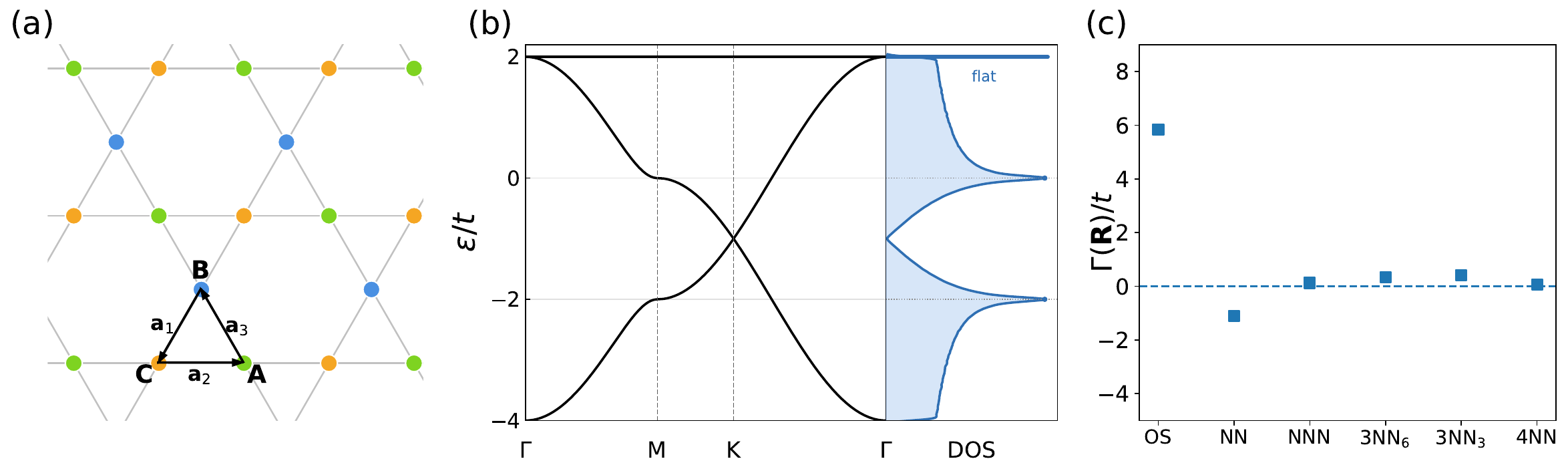}} 
\caption{(a) The real-space lattice structure. A, B, and C denote the sublattice indices, and $\mathbf a_i$ are the sublattice vectors. (b) The energy dispersion (left) and density of states (right) of the tight-binding model. The horizontal guides in the DOS mark the two van Hove singularities, and the short blue segment at $\epsilon=2t$ denotes the flat-band delta function. (c) The real-space interaction vertex $\Gamma(\mathbf R)$ through fourth-nearest neighbors at $U=3t$ and $\mu=0.3t$. The onsite component includes the bare Hubbard interaction, represented by the $U/2$ term in the symmetrized vertex convention. The 3NN channel contains two inequivalent types of same-sublattice bonds: a six-bond $D_6$ orbit, denoted $\mathrm{3NN}_6$, and a three-bond orbit, denoted $\mathrm{3NN}_3$.
 }
\label{fig:1}
\end{figure*}
\par Spin and charge fluctuations generate the RPA pairing interaction~\cite{scalapino_spinfluc_1986}
\begin{widetext}
\begin{equation}
H_{\mathrm{RPA}}=\sum_{\kv\kv'\q}c^\dag_{\kv+\qt\mu_1\uparrow}c^\dag_{-\kv+\qt\mu_2\downarrow}\big[    \Gamma^{\mu_1\mu_2}_{s}(\kv-\kv')c_{\kv'+\qt\mu_1\downarrow}c_{-\kv'+\qt\mu_2\uparrow}+\Gamma^{\mu_1\mu_2}_c(\kv-\kv')c_{-\kv'+\qt\mu_2\downarrow}c_{\kv'+\qt\mu_1\uparrow}\big]
\label{eq:RPA}
\end{equation}
\end{widetext}
where $\mu_1,\mu_2$ label sublattices and $\Gamma_s,\Gamma_c$ denote the spin and charge vertices, respectively. For spin-singlet BCS pairing, we can replace both vertices in~\cref{eq:RPA} by their average $\Gamma=(\Gamma_s+\Gamma_c)/2$.
\par The Fourier transform of $\Gamma$ reveals onsite repulsion and attraction concentrated on NN bonds [\cref{fig:1}(c)]. This NN attraction dominates above the lower vHs, away from the upper vHs and the flat band.
To study the pairing instability and pair fluctuations, we retain only this attraction and project onto the spin-singlet sector:
\begin{equation}
    H_{\text{eff}}=H_0-\frac{g}{2}\sum_{<ij>}h^\dag_{ij}h_{ij},\label{eq:eff}
\end{equation}
where $H_0$ describes NN hopping, $g>0$ is the attraction strength, and $h^\dag_{ij}\equiv c^\dag_{i\uparrow}c^\dag_{j\downarrow}-c^\dag_{i\downarrow}c^\dag_{j\uparrow}$ creates an unnormalized singlet.
In the Supplemental Material we assess the NN truncation by including onsite and bond interactions through 4NN.

\paragraph{$T$-matrix of the pairing interaction.}The pairing interaction can be written as
\begin{equation}  H_{\text{RPA}}=\sum_{\kv\kv'\q,\mu,\nu}b^{\dag}_{\kv\q,\mu}\Gamma^{\mu\nu}(\kv-\kv')b_{\kv'\q,\nu},
\end{equation}
where $\mu$ and $\nu$ are the bond indices $(AB,BA,BC,CB,CA,AC)$, and $b^{\dag}_{\kv\q,\mu}\equiv c^\dag_{\kv+\qt,\mu_1\uparrow}c^\dag_{-\kv+\qt,\mu_2\downarrow}$.
The symbols $\mu_1$ and $\mu_2$ denote the endpoint sublattices of bond $\mu$; for example, if $\mu=AB$, then $\mu_1=A$ and $\mu_2=B$. Numerical calculations show no instability in the parity-odd component of $\Gamma$, so we retain only the parity-even part, $\Gamma^{\mu\nu}=-gJ^{\mu\nu}\phi^\mu(\kv)\phi^{\nu*}(\kv')$, where $\phi^\mu(\kv)=\cos(\mathbf r_\mu\cdot\kv)$. Here $\mathbf r_\mu$ points from sublattice $\mu_1$ to $\mu_2$ in~\cref{fig:1}(a); for example, if $\mu=AB$, then $\mathbf r_\mu=\mathbf a_3$. The matrix $J$ imposes the constraint on the sublattice indices:
$J=\begin{pmatrix}
    1 & 1\\
    1 & 1
\end{pmatrix}\oplus\begin{pmatrix}
    1 & 1\\
    1 & 1
\end{pmatrix}\oplus\begin{pmatrix}
    1 & 1\\
    1 & 1
\end{pmatrix}$.
\par To investigate the BCS instability, we consider the $T$-matrix in the $G_0G_0$ formalism.
\begin{equation}
    t_0(Q)=- J \frac{1}{\frac{1}{g}-\chi_0(Q) J}\ .
\end{equation}
$\chi_0$ is defined as 
\begin{equation}
    \chi_0^{\mu\nu}(Q)=\sum_K G_0^{\mu_1\nu_1}(K)G_0^{\mu_2\nu_2}(Q-K)\phi^{\mu}_{\kv-\q/2}\phi^{\nu*}_{\kv-\q/2}.
\end{equation}
where $G_0$ is the free Green's function. We define $K\equiv(i\omega_n,\kv)$ and $Q\equiv(i\Omega_m,\q)$, where $\omega_n$ and $\Omega_m$ are the fermionic and bosonic Matsubara frequencies, respectively, and use the four-momentum summation convention $\sum_K\equiv T\sum_{\kv,n}$. The instability occurs when $t(0)$ diverges. Because $t(Q)$ is a matrix, one of its eigenvalues diverges first. The matrix $J$ is similar to $\operatorname{diag}(2,2,2,0,0,0)$. The zero-eigenvalue subspace cannot produce a divergence, so we need only consider the subspace spanned by $\ket{\Gamma_1},\ket{\Gamma_2},\ket{\Gamma_3}$, where $\ket{\Gamma_1}=(1,1,0,0,0,0)^{\text T}$, $\ket{\Gamma_2}=(0,0,1,1,0,0)^{\text T}$, and $\ket{\Gamma_3}=(0,0,0,0,1,1)^{\text T}$.

Now the problem reduces to finding the pole of 
\begin{eqnarray}
   t^{-1}(0)=-\frac{1}{2g}+\chi(0) 
\end{eqnarray}
where we have used the fact that $J=2$ in this subspace. 
\par We now consider the symmetry of the $T$-matrix.
The rows and columns of $J$ are labeled by sublattice indices. Under a $D_6$ transformation of the lattice, $J$ transforms as $J\mapsto\Lambda^T J\Lambda=J$, so $[J,\Lambda]=0$. Similarly, the zero-frequency pairing susceptibility transforms as $\chi(\mathbf q)\mapsto\Lambda^T\chi(R\mathbf q)\Lambda$, where $R$ acts on the vector $\mathbf q$. At $\mathbf q=0$, we therefore have $[\chi(0),\Lambda]=0$, which implies
\begin{equation}
    \big[t(0),\Lambda\big]=0,
\end{equation}

Thus, $t(0)$ has $D_6$ symmetry, and its eigenvectors can be classified according to the irreducible representations of $D_6$.
Remember we are restricted to the subspace $\mathcal H=\langle\  \ket{\Gamma_1},\ket{\Gamma_2},\ket{\Gamma_3}\ \rangle$. This space can be decomposed as
\begin{equation}
    \mathcal H=\langle\  \ket{\Gamma_1},\ket{\Gamma_2},\ket{\Gamma_3}\ \rangle=A_1\oplus E_2 .
\end{equation}
$A_1$ corresponds to the $s$-wave symmetry on NN bonds, whereas $E_2$ comprises the two $d$-wave components on NN bonds. To identify the leading instability, we project the bare pairing susceptibility $\chi_0(0)$ onto each symmetry sector and find the state with the largest eigenvalue.
\par
\begin{figure}[t]
\centering
\includegraphics[width=0.98\columnwidth]{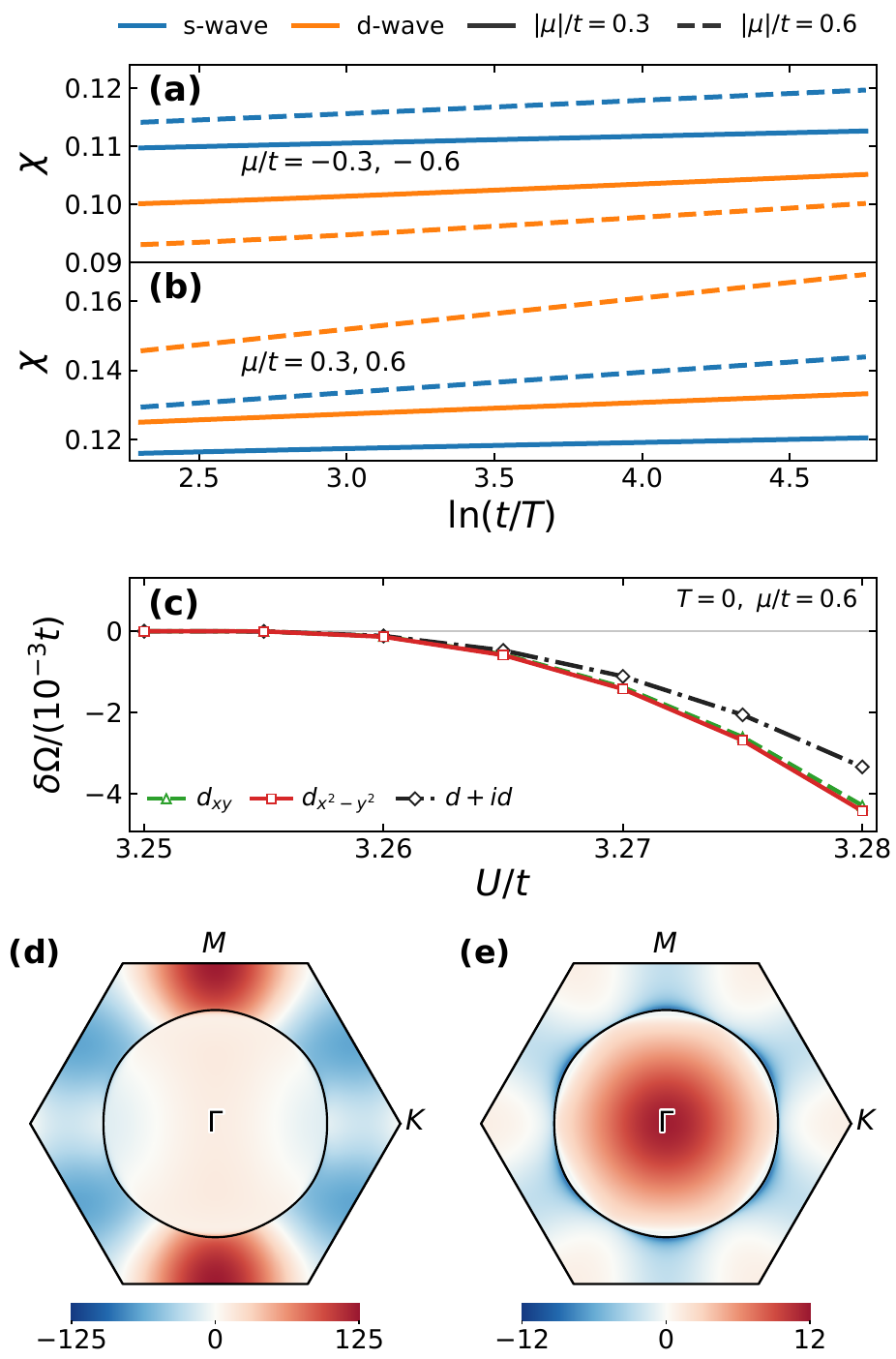}
\caption{(a,b) NN pair susceptibilities below and above the upper vHs. (c) Self-consistent grand potentials per cell relative to the normal state, $\delta\Omega=\Omega_{\mathrm{SC}}-\Omega_{\mathrm N}$, with the RPA vertex evaluated at $T=0.001t$. (d,e) Energy gain at matched amplitudes for $U=3.28t$, $\mu=0.6t$, $T=0$: (d) pointwise and (e) $C_6$ average. Red favors $d_{x^2-y^2}$, blue favors $d+id$, and the black contour marks the normal-state Fermi surface. Note the different color scales (units of $10^{-3}t$).}
\label{fig:2}
\end{figure}

 In~\cref{fig:2}(a,b), we plot the NN pairing susceptibilities at $\mu/t=-0.3,-0.6$ and $\mu/t=0.3,0.6$, respectively. Extended $s$-wave pairing is favored at both negative chemical potentials, whereas $d$-wave pairing is favored at both positive chemical potentials.
\par The two $E_2$ components are degenerate at linear order. Longer-range interactions appreciably modify the NN pairing mode (see Supplemental Material), so we retain all channels through 4NN to compare self-consistent grand potentials at $T=0$ [\cref{fig:2}(c)].
Chiral $d+id$ pairing is slightly favored when the maximum quasiparticle gap on the normal-state Fermi surface is $\lesssim 10^{-3}t$.
As this gap grows to a few percent of $t$, real $d_{x^2-y^2}$ pairing becomes favorable, as in the NN model.
Given the intermediate-to-strong coupling inferred from tunneling spectra of $\mathrm{CsV_3Sb_5}$~\cite{wang_chiral_charge_2021,chen_roton_2021}, we expect the real $d_{x^2-y^2}$ state to be more relevant to this material than the chiral $d+id$ state.

\paragraph{Energetics of nematic pairing.}To understand why real $d$-wave pairing can be favored over $d+id$, we compare the self-consistent $d_{x^2-y^2}$ solution $\Delta_1$ with the trial state $\Delta_{\rm ch}=(\Delta_1+i\Delta_2)/\sqrt{2}$. We construct the $d_{xy}$ partner $\Delta_2$ using the same $E_2$ amplitudes as for $\Delta_1$, so the quadratic interaction term is unchanged. At $T=0$, $\Omega_{\rm ch}-\Omega_{\rm real}$ is the zone average of
\begin{equation*}
 \delta\omega(\kv)=\sum_{n=1}^3
 \big[E_{n,\mathrm{real}}(\kv)-E_{n,\mathrm{ch}}(\kv)\big],
\end{equation*}
where $E_n$ are the positive Bogoliubov energies. Averaging $\delta\omega$ over the six rotations of $\kv$ preserves the integral and reveals two competing regions [\cref{fig:2}(d,e)]. The Fermi surface favors the chiral state, whereas the region around $\Gamma$ favors the real state.
\par In the usual intraband picture, chiral $d+id$ pairing gains condensation energy by lifting the nodes of the real $d$-wave state~\cite{Kiesel_interf_2012}. For the two real intraband gaps $f_1,f_2$, the chiral combination satisfies $|f_{\rm ch}|^2=(f_1^2+f_2^2)/2$. The Fermi surface is thus fully gapped unless the two components have a common node. By $E_2$ symmetry, $|f_{\rm ch}|^2=\overline{f_1^2}$, so the chiral state distributes the same pairing strength evenly over symmetry-related momenta. At fixed band energy $\xi$, the quasiparticle energy $\sqrt{\xi^2+x}$ is concave in the squared gap $x$ and enters the grand potential with a minus sign. Opening a gap near the nodes therefore saves more energy than is lost by reducing the gap elsewhere.
\par At $\Gamma$, the upper dispersive band and the flat band are degenerate. For this subspace we choose the orthonormal basis $\big\{(1,0,-1)^{\rm T}/\sqrt{2},\,(1,-2,1)^{\rm T}/\sqrt{6}\big\}$ in sublattice space. With the Bravais lattice constant set to unity, the projected Hamiltonian near $\Gamma$ reads
\begin{equation*}
 h(\kv)=\xi_\Gamma I_2-\frac{t}{4}
 \begin{pmatrix} k_x^2 & -k_x k_y\\ -k_x k_y & k_y^2\end{pmatrix}
 +O(k^4).
\end{equation*}
One band stays flat at $\xi_\Gamma=2t-\mu$; the other bends down by $tk^2/4$ to this order. In particle--hole space,
\begin{equation*}
 \mathcal H_{\rm BdG}(\kv)=
 \begin{pmatrix}
 h(\kv)&-\Delta(\kv)\\
 -\Delta^\dagger(\kv)&-h(\kv)
 \end{pmatrix}.
\end{equation*}
Squaring gives $\Delta h-h\Delta$ in the upper right block.
At $\Gamma$, unlike at generic $\kv$, $h=\xi_\Gamma I_2$ commutes with $\Delta$, so
\begin{equation*}
 \mathcal H_{\rm BdG}^2(\mathbf 0)=\xi_\Gamma^2 I_4+
 \begin{pmatrix}
 \Delta\Delta^\dagger & 0\\
 0 & \Delta^\dagger\Delta
 \end{pmatrix}.
\end{equation*}
The eigenvalues $\lambda_j$ of $\Delta\Delta^\dagger$ give $E_j=\sqrt{\xi_\Gamma^2+\lambda_j}$. At $\Gamma$ the projected gaps are $\Delta_1=D\sigma_z$ and $\Delta_2=D\sigma_x$. Now the \emph{real} state shares the pairing strength equally, $(\lambda_1,\lambda_2)=(D^2,D^2)$, while the chiral state concentrates it in one mode, $(2D^2,0)$. The same concavity therefore favors real pairing in this doublet:
\begin{equation*}
 2\sqrt{\xi_\Gamma^2+D^2}-\sqrt{\xi_\Gamma^2+2D^2}-|\xi_\Gamma|>0 .
\end{equation*}
Lattice symmetry fixes the form of the projected gaps. The resulting mechanism is independent of the pairing range and extends to other models with similar band degeneracies and pairing symmetries.
\par In the full three-band calculation, the gain around $\Gamma$ outweighs the chiral advantage near the Fermi surface. At fixed amplitudes, switching off only the pairing between the flat band and the band crossing the Fermi surface reverses the sign of the zone average of $\delta\omega$. Thus even an unoccupied flat band can favor nematic pairing.

\paragraph{Pair fluctuation theory.}The equations of motion yield a $G_0G$ pair susceptibility~\cite{chen_pairfluc_1998,chen_pairfluc_1999,wang_BKT_2020}. To obtain $\chi(Q)$ from $\chi_0(Q)$, we dress only the $G_0(K)$ line, retaining $G_0(Q-K)$ and both bond form factors. The dressed propagator satisfies $G^{-1}(K)=G^{-1}_0(K)-\Sigma(K)$, with
\begin{eqnarray}
    \Sigma^{\mu}(K)=\sum_{Q,mn}t^{\mu_1m,\mu_2n}(Q)\phi^{\mu_1m}_{\kv-\qt}G^{mn}_0(Q-K)\phi^{n\mu_2}_{\kv-\qt}\ .
\end{eqnarray}
We project the $T$-matrix onto the chosen pairing channel $\ket\Gamma$. Expanding the inverse of the projected propagator near $Q=0$ yields the pole form
\begin{eqnarray}
    t(Q)\sim& \bra\Gamma t(Q)\ket\Gamma \ket\Gamma \bra\Gamma\nonumber\\
    \sim& \frac{a^{-1}_0}{i\Omega-B^{ij}q_i q_j+\mu_{pair}}\ket\Gamma \bra\Gamma .
\end{eqnarray}
Since $t(Q)$ peaks sharply at $Q=0$, we neglect the $Q$ dependence of $G_0$ and the form factors in the self-energy but retain it in $t(Q)$. In this pseudogap approximation, with
$\Delta^2_{\text{pg}}=-T\sum_{Q\neq 0}\bra\Gamma t(Q)\ket\Gamma$, we obtain
\begin{align}
    \Sigma^{\mu}(K)\sim-\Delta_{\text{pg}}^2 \mathcal P_{\Gamma}^{\mu_1m,\mu_2n}\phi^{\mu_1m}_\kv G^{mn}_0(-K)\phi^{n\mu_2}_\kv
\end{align}
where $\mathcal P_{\Gamma}=\ket\Gamma\bra\Gamma$. With $\Delta_\Gamma^{\mu}(\kv)=\Delta_{\text{pg}}\braket{\mu}{\Gamma}\phi^{\mu}(\kv)$, the self-energy takes the BCS form
\begin{align}
    \Sigma^{\mu}(K)\sim -\big(\Delta_\Gamma(\kv)G_0(-K)\Delta_\Gamma(\kv)\big)^{\mu}\ . 
\end{align}

\begin{figure*}[!htbp]
\centerline{\includegraphics[clip,width=\textwidth]{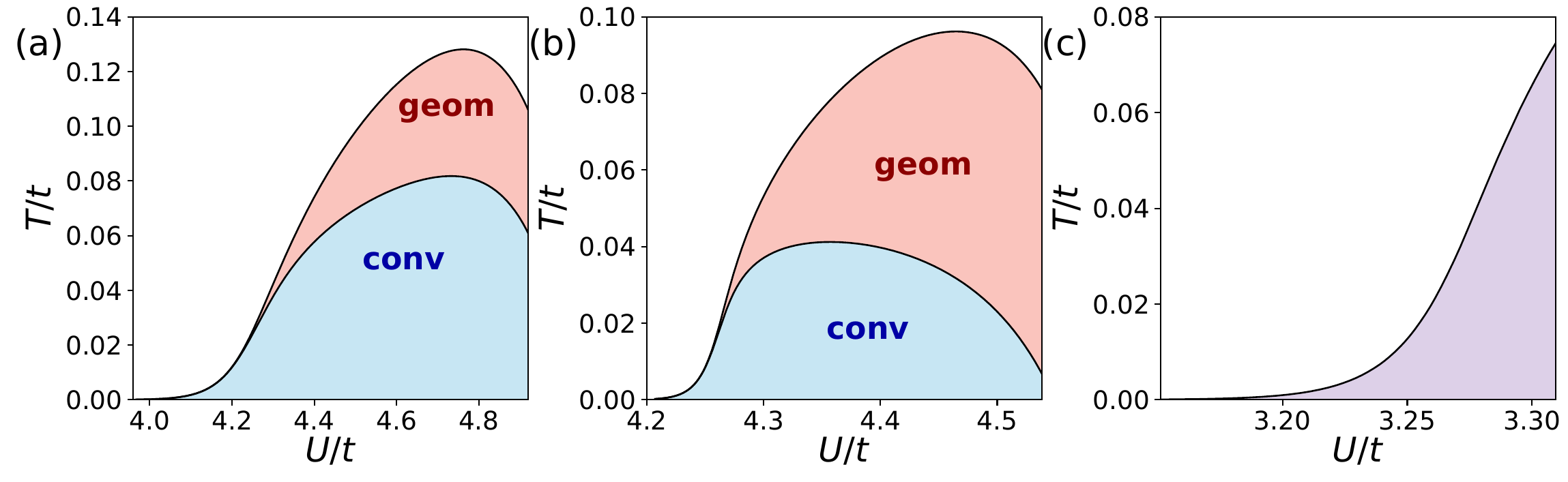}} 
\caption{BKT transition temperature $T_{\text{BKT}}$ as a function of Hubbard $U$ within prescribed pairing channels of the NN truncation, with the finite pair chemical potential determined self-consistently. The mapping from $U$ to the effective NN attraction is recomputed from $\chi_0(\mathbf q)$. 
(a, b) Results for extended $s$-wave ($A_1$) pairing at (a) $\mu = -1.4t$ and (b) $\mu = -0.6t$. The blue and red regions represent the conventional and geometric contributions, respectively. 
(c) $T_{\text{BKT}}$ for real $d_{x^2-y^2}$-wave ($E_2^{(2)}$) pairing at $\mu = 0.6t$.}
\label{fig:3}
\end{figure*}

Here $\mu$ labels a bond component of the $D_6$ representation and fixes the sublattice matrix element $(\mu_1,\mu_2)$.
\par The pole gives the pair dispersion $E_{\mathbf q}=B^{ij}q_iq_j-\mu_{pair}$. The corresponding pair density is
\begin{equation}
    n_B=
    \int_{\mathrm{BZ}}\frac{d^2q}{(2\pi)^2}
    b(B^{ij}q_i q_j-\mu_{pair}) .
    \label{eq:pg}
\end{equation}
Here $b(x)=1/(e^{\beta x}-1)$.
\par For a weakly interacting gas of pairs in two dimensions, the BKT criterion is~\cite{popov_qft_1983,Prokofev_BKT_2001,Prokofev_bosegas_2002}
\begin{equation}
    \frac{n_B}{M_B}=\frac{\mathcal D^{\text{crit}}_{B}}{2\pi}T \label{eq:BKT}
\end{equation}
where $M_B\equiv 1/(2\sqrt{\det B})$. The critical phase-space density depends weakly on the boson--boson coupling $\tilde g$~\cite{Prokofev_BKT_2001}. We set $\mathcal D_B^{\text{crit}}=4.9$, consistent with experiment at $\tilde g=2.76$~\cite{Murthy_observation_2015}.
\par At fixed $(\mu,g)$, we solve the projected pole condition and~\cref{eq:pg,eq:BKT} self-consistently for $\Delta_{\text{pg}}$ and $T_{\text{BKT}}$.

\paragraph{Analysis of inverse pair mass.}To describe the pair dispersion, we evaluate the momentum expansion of the inverse $T$-matrix, which depends only on $\chi(Q)$. For convenience, we define the symmetry factor for a pairing symmetry $\Gamma$ as $\phi^{\Gamma,\mu}_\kv:=\Gamma_{\mu}\phi^{\mu}_\kv$. With this definition, we can write
$\bra\Gamma\chi(Q)\ket\Gamma=\sum_K \mathrm{Tr} \big(G_0(Q-K)\phi^{\Gamma}_{\kv-\qt} G(K) \phi^{\Gamma*}_{\kv-\qt}\big)$.
We first analyze extended $s$-wave pairing. A key feature of this state is that its order parameter has the same matrix structure as the nearest-neighbor hopping matrix. Consequently, $G_0$, $G$, and $\phi^{s}_\kv$ share the same band basis; that is, BCS pairing does not change the band eigenstates. Hence, the inverse pair mass can be separated into conventional and geometric parts. The conventional part arises from the dispersion of the Bloch bands and the symmetry factors, whereas the geometric part stems from the momentum dependence of the Bloch states. In the BCS limit, the geometric part reduces to 
\begin{equation}
    B^{ij}_{geom}\sim\frac{1}{4|a_0|}\sum_{\kv}\frac{\tanh(\beta E_{\tilde m}/2)}{2 E_{\tilde m}}\phi^{\tilde m}\phi^{\tilde m} g_{\tilde m}^{ij}
    \label{eq:QM}
\end{equation}
where $\tilde m$ is the band that crosses the Fermi surface, and $g_{\tilde m}^{ij}$ is its quantum metric tensor, which measures the distance between nearby Bloch states. The quantum metric enters~\cref{eq:QM} much as it enters the superfluid weight for onsite pairing~\cite{Torma_bandgeo_2017}. Our expression holds when the order parameter commutes with the hopping matrix:
\begin{equation}
    [\Delta_{\Gamma}(\kv),H_0(\kv)]=0.
\end{equation}
\par For $d_{x^2-y^2}$ pairing, however, the order parameter does not commute with the hopping matrix. All contributions to the inverse pair mass are interband. Therefore, the inverse pair mass $B^{ij}$ cannot be decomposed into separate geometric and conventional parts. The details of the calculation are provided in the Supplemental Material.
\par The inverse pair mass tensor $B^{ij}$ is isotropic for extended $s$-wave pairing and anisotropic for $d_{x^2-y^2}$ pairing. The principal axes for the $d_{x^2-y^2}$ state are the $x$ and $y$ axes. This reduction from sixfold to twofold symmetry is consistent with the observed twofold transport anisotropy~\cite{xiang_twofold_2021,wang_two-fold_2024}.

\paragraph{Numerical results.}We determine the BKT transition temperature $T_{\text{BKT}}$ self-consistently for a given chemical potential $\mu$ and Hubbard interaction $U$. We first use RPA to obtain 
the effective Hamiltonian $H_{\text{eff}}$ in~\cref{eq:eff} for fixed $U$ and $\mu$. We then use pair fluctuation theory to compute the BKT transition temperature self-consistently. Because the dependence 
of the RPA on temperature is weak, we fix $T=0.001t$ in the first step.
It should be noted that the present calculation is qualitative, as the self-energy corrections from density-wave fluctuations are not included. In the regime where $U$ is large, these fluctuations become significant and can no longer be neglected.
\par The result is presented in~\cref{fig:3}.  The BKT transition temperatures for $\mu=-1.4t$ and $\mu=-0.6t$ are plotted in~\cref{fig:3}(a) and~\cref{fig:3}(b), respectively. 
They both belong to extended $s$-wave pairing. In the weak-coupling regime, the conventional contribution dominates. 
As the Hubbard $U$ increases, the geometric contribution becomes comparable to the conventional part, playing an increasingly important role in determining $T_{\text{BKT}}$. 
The result for $d_{x^2-y^2}$ pairing at $\mu=0.6t$ is plotted in~\cref{fig:3}(c). This is the NN-truncated real $d_{x^2-y^2}$ branch, motivated by the 4NN energy comparison at larger $U$. 
As noted above, the inverse pair mass for $d_{x^2-y^2}$ pairing cannot be decomposed into conventional and geometric parts because the order parameter does not commute with the hopping matrix. Density-wave fluctuations become important at large $U$; consequently, the strong-coupling regime shown in~\cref{fig:3}(a,b) is not accessible for this case.

\paragraph{Conclusions.}In summary, we have studied superconductivity in the repulsive kagome Hubbard model away from the upper vHs. We find that spin and charge fluctuations induce a nearest-neighbor attraction that favors extended $s$-wave pairing below the upper vHs and $d$-wave pairing above it. Our mean-field analysis reveals why the nematic $d_{x^2-y^2}$ state can prevail over the fully gapped chiral $d+id$ state. At stronger coupling, the energy gained from interband pairing with the unoccupied flat band near $\Gamma$ can outweigh the cost of nodes on the Fermi surface.
\par We also extend the pseudogap approximation to this multiband system and calculate the BKT transition temperature for extended $s$ and real $d_{x^2-y^2}$ pairing. Quantum geometry plays an increasingly important role in the $s$-wave transition as the repulsion grows. In the nematic state, anisotropic pair motion offers a possible explanation for the twofold transport response observed in kagome metals.
\par Our results show that even a flat band entirely above the Fermi level can tip the balance between chiral and nematic superconductivity.

\paragraph{Acknowledgments.}This work was supported by the Innovation Program 
for Quantum Science and Technology (Grant No. 2021ZD0301904).

\bibliography{kagomeSC}

\end{document}


\title{\Large\bfseries Supplemental Material for
``Flat-Band-Assisted Nematic Superconductivity in the Repulsive Kagome Hubbard Model''}

\author[1,2,3]{Pengyi Chen}
\author[1,2,3]{Kaichao Zhang}
\author[1,2,3]{Junru Wu}
\author[2,3]{Lin Sun}
\author[1,2,3]{Chuping Li}
\author[1,2,3]{Yuxuan Wu}
\author[1,2,3]{Dingli Yuan}
\author[1,2,3, *]{Qijin Chen}
\renewcommand{\Affilfont}{\itshape\small}
\affil[1]{Hefei National Research Center for Physical Sciences at the Microscale and School of Physical Sciences, University of Science and Technology of China, Hefei, Anhui 230026, China}
\affil[2]{Shanghai Research Center for Quantum Science and CAS Center for Excellence in Quantum Information and Quantum Physics, University of Science and Technology of China, Shanghai 201315, China}
\affil[3]{Hefei National Laboratory, University of Science and Technology of China, Hefei 230088, China}
\affil[*]{Corresponding author: qjc@ustc.edu.cn}
\maketitle
\vspace{1em}

\section{Calculation of the RPA Interaction}\label{apx:RPA}
The RPA-induced pairing interaction is
\begin{align}
H_{\mathrm{RPA}}=&\sum_{\kv\kv'\q,\mu}V^{\mu_1 \mu_3}_{\mu_2 \mu_4}(\kv,\kv')c^\dag_{\kv+\qt \mu_1\uparrow}c^\dag_{-\kv+\qt\mu_2\downarrow}\nonumber\\
    &c_{-\kv'+\qt\mu_3\downarrow}c_{\kv'+\qt\mu_4\uparrow}.
\end{align}
Because we consider only the onsite Hubbard repulsion, the sublattice indices $\mu_i$ obey the following constraints: $\mu_1=\mu_3,\mu_2=\mu_4$ for the spin-fluctuation vertex $\Gamma_s$ and $\mu_1=\mu_4,\mu_2=\mu_3$ for the charge-fluctuation vertex $\Gamma_c$. Hence, we have
\begin{equation}
H_{\mathrm{RPA}}=\sum_{\kv\kv'\q}c^\dag_{\kv+\qt\mu_1\uparrow}c^\dag_{-\kv+\qt\mu_2\downarrow}\big[    \Gamma^{\mu_1\mu_2}_{s}(\kv-\kv')c_{\kv'+\qt\mu_1\downarrow}c_{-\kv'+\qt\mu_2\uparrow}+\Gamma^{\mu_1\mu_2}_c(\kv-\kv')c_{-\kv'+\qt\mu_2\downarrow}c_{\kv'+\qt\mu_1\uparrow}\big]
\label{eq:RPA}
\end{equation}
where $\mu_1,\ \mu_2$ are the sublattice indices and $\Gamma_{s/c}$ are the interaction vertices from RPA:
\begin{equation}
    \Gamma_s(\p)=U^2\chi_{\text{ph}}(\p) [1-U\chi_{\text{ph}}(\p)]^{-1},
\end{equation}
\begin{equation}
\Gamma_c(\p)=U^3 \chi_{\text{ph}}^2(\p)[1-U^2 \chi^2_{\text{ph}}(\p)]^{-1}.
\end{equation}
Here $\chi_{\text{ph}}(\q)$ is the matrix-valued Lindhard function
\begin{align}
\chi_{\text{ph}}^{\mu_1\mu_2}(\q)=\sum_{k,\alpha\beta}\Lambda^{\mu_1}_\alpha(\kv)\Lambda^{\mu_1*}_\beta(\kv-q)\frac{f(\xi^\beta_{\kv-\q})-f(\xi^\alpha_{\kv})}{\xi^\alpha_\kv-\xi^\beta_{\kv-\q}}\Lambda^{\mu_2*}_\alpha(\kv)\Lambda^{\mu_2}_\beta(\kv-\q)
\end{align}
where $\Lambda_\alpha^{\mu_i}=\braket{\mu_i}{\alpha_\kv}$ is the projection of the Bloch function $\ket {\alpha_\kv}$ onto sublattice $\mu_i$.
\par The zero-frequency pairing function $\phi^{\mu_1\mu_2}(\kv):=\langle c_{-\kv \mu_2\downarrow}c_{\kv \mu_1 \uparrow}\rangle$ carries two sublattice indices and one momentum label. The spin-singlet condition is $\phi^{\mu_1\mu_2}(\kv)=\phi^{\mu_2\mu_1}(-\kv)$. Because we consider only spin-singlet pairing, we symmetrize $\phi^{\mu_1\mu_2}(\kv')$ and $\phi^{\mu_2\mu_1}(-\kv')$ to obtain
\begin{align}
    H_{\text{RPA,s}}=&\sum_{\kv\kv',\mu_1 \mu_2}c^\dag_{\kv+\qt\mu_1\uparrow}c^\dag_{-\kv+\qt\mu_2\downarrow}\Gamma^{\mu_1\mu_2}(\kv-\kv')\nonumber\\
    &\big(c_{-\kv'+\qt\mu_2\downarrow}c_{\kv'+\qt\mu_1\uparrow}
    +c_{\kv'+\qt\mu_1\downarrow}c_{-\kv'+\qt\mu_2\uparrow}\big)\label{eq:H_s}
\end{align}
where $\Gamma=\frac{\Gamma_s+\Gamma_c}{2}$. Fourier transforming~\cref{eq:H_s} yields 
\begin{align}
    H_{\text{RPA,s}}=&\sum_{ij}\Gamma(\mathbf R_i-\mathbf R_j)c^\dag_{i\uparrow}c^\dag_{j\downarrow}(c_{j\downarrow}c_{i\uparrow}+c_{i\downarrow}c_{j\uparrow})\nonumber\\
    =&-g_0\sum_i n_{i\uparrow}n_{i\downarrow}
    +\sum_{i>j}\Gamma(\mathbf R_i-\mathbf R_j)h^\dag_{ij}h_{ij},
    \label{eq:rpa_real_space_onsite}
\end{align}
where $i$ and $j$ label lattice sites and
$n_{i\sigma}=c_{i\sigma}^\dagger c_{i\sigma}$.
All normalization factors in the $i=j$ term have been absorbed into the
onsite interaction constant $g_0\equiv-2\Gamma(\mathbf0)$ in the present
normalization; with the sign convention in
\cref{eq:rpa_real_space_onsite}, $g_0>0$ denotes attraction and $g_0<0$
repulsion. Because $\Gamma(\mathbf R)$ respects the lattice symmetry, its
real-space components can be organized into the onsite channel and finite-range bond
channels. For the pairing instability and pair fluctuations, the main text
retains only the nearest-neighbor (NN) attraction. Here
we give the interaction when the onsite channel and all bonds through
fourth-nearest neighbors (4NN) are retained.

\subsection{Onsite and bond-vector expansion through fourth-nearest neighbors}
Let $r$ label either an onsite channel or a bond. Following the notation of the main text, 
the symbol $r_i$ records only the sublattice index of
endpoint $i$. It carries no information about the neighbor shell or bond
displacement. For example, if $r$ is an $AB$ bond in the NN channel and $s$
is an $AC$ bond in the NNN channel, then $r_1=s_1=A$, even though $r$ and $s$
belong to different bonds. A bond $r$ is represented by its sublattice indices and the displacement 
vector $\mathbf b_r$ from the first point to the second: 
\begin{equation}
    r=(r_1,r_2,\mathbf b_r).
\end{equation}
For an inter-sublattice bond, its reversed ordered bond $\bar r$ satisfies
\begin{equation}
 (\bar r_1,\bar r_2,\mathbf b_{\bar r})
 =(r_2,r_1,-\mathbf b_r).
 \label{eq:reverse_bond}
\end{equation}
For a same-sublattice bond, only one representative of the unoriented pair
$\{\mathbf b_r,-\mathbf b_r\}$ is retained.

The inversion-even form factor carried by channel $r$ is
\begin{equation}
    \phi^r(\kv)=\frac{e^{i\kv\cdot\mathbf b_r}
    +e^{-i\kv\cdot\mathbf b_r}}{2}
    =\cos(\kv\cdot\mathbf b_r)
    =\phi^{\bar r}(\kv),
    \label{eq:bond_cosine_basis}
\end{equation}
where the final equality applies to an inter-sublattice reversal pair. In
particular, each onsite channel has the constant form factor
$\phi^{(aa;\mathbf0)}(\kv)=1$.
This factor follows directly from the even-parity projection of the real-space RPA vertex. For a pair of inversion-related bonds $\pm\mathbf b$,
\begin{align}
 \Gamma_{\mathbf b}(\p)
 &=2\Gamma(\mathbf b)\cos(\p\cdot\mathbf b),\nonumber\\
 \frac{\Gamma_{\mathbf b}(\kv-\kv')
 +\Gamma_{\mathbf b}(\kv+\kv')}{2}
 &=2\Gamma(\mathbf b)
 \cos(\kv\cdot\mathbf b)\cos(\kv'\cdot\mathbf b).
 \label{eq:even_rpa_projection}
\end{align}
The sine--sine contributions cancel in this spin-singlet projection. We now define the Cooper-pair operator
\begin{equation}
 b^\dagger_{\kv\q,r}
 =c^\dagger_{\kv+\qt,r_1\uparrow}
  c^\dagger_{-\kv+\qt,r_2\downarrow},
 \label{eq:ordered_bond_pair}
\end{equation}
The onsite-plus-bond RPA interaction truncated after 4NN can then be written as
\begin{align}
 H_{\mathrm{RPA,s}}
 &=\sum_{\kv\kv'\q}\sum_{r,s\in\mathcal B}
 b^\dagger_{\kv\q,r}\,
 \Gamma^{rs}(\kv,\kv')\,
 b_{\kv'\q,s},\nonumber\\
 \Gamma^{rs}(\kv,\kv')
 &=-\mathcal Z^{rs}\,
 \phi^r(\kv)\phi^{s*}(\kv').
 \label{eq:rpa_4nn_bond_kernel}
\end{align}
Here
$\mathcal B=\mathcal B_0\cup\mathcal B_1\cup\mathcal B_2\cup
\mathcal B_3\cup\mathcal B_4$ contains the onsite channel and all bond
channels from NN to 4NN. A positive coefficient in $\mathcal Z$ denotes
attraction, as in the NN convention of the main text. The channel label
contains both the displacement and the endpoint sublattices.

The symmetries and bases of the onsite and finite-length bonds are collected in
\cref{apx:k-space-matrices}, so we do not repeat the channel catalog here.

The sublattice selection rule for a channel $\mathcal O \in \mathcal B$ is most compactly expressed as
\begin{equation}
 \mathcal Z^{rs}_{\mathcal O}=g_{\mathcal O}
 \begin{cases}
  \delta_{rs}, & r_1=r_2,\\[2pt]
  \delta_{s,r}+\delta_{s,\bar r}, & r_1\neq r_2,
 \end{cases}
 \qquad r,s\in\mathcal O,
 \label{eq:bond_Z_selection}
\end{equation}
and it vanishes when $r$ and $s$ belong to different real-space channels. The onsite channel has $g_{\mathcal O}=g_0$ and therefore contributes
$g_0I_3$, where $I_3$ is the $3\times3$ identity matrix. Thus, an onsite or same-sublattice bond channel couples only to
itself. For an inter-sublattice bond, the two allowed channels are the same
ordered bond and its exact reverse. Indeed,
\begin{equation}
 \begin{pmatrix}B_r^\dagger&B_{\bar r}^\dagger\end{pmatrix}
 \underbrace{\begin{pmatrix}1&1\\1&1\end{pmatrix}}_{J_2}
 \begin{pmatrix}B_r\\B_{\bar r}\end{pmatrix}
 =(B_r^\dagger+B_{\bar r}^\dagger)
  (B_r+B_{\bar r}),
 \label{eq:reverse_bond_block}
\end{equation}
where $B_r^\dagger=\sum_{\kv}\phi^r(\kv)b^\dagger_{\kv\q,r}$.
After every inter-sublattice bond is placed next to its reverse, the full coefficient matrix is therefore
\begin{equation}
 \boxed{\mathcal Z=
 g_0I_3\oplus g_1J_2^{\oplus3}\oplus
 g_2J_2^{\oplus3}\oplus
 g_{3,6}I_6\oplus g_{3,3}I_3\oplus
 g_4J_2^{\oplus6}.}
 \label{eq:Z_through_4nn}
\end{equation}
Here $g_0$ denotes the onsite interaction, whereas the $g_i$ denote the NN--4NN couplings. The two inequivalent 3NN bond orbits are assigned couplings $g_{3,6}$ and $g_{3,3}$ because they contain six and three bonds, respectively.

For an inter-sublattice channel, we use $g_n=-2\Gamma(\mathbf b_n)$
($n=1,2,4$), where $\mathbf b_n$ is a representative bond. For the two
same-sublattice 3NN orbits, we define
\begin{equation*}
 g_{3,6}=-4\Gamma(\mathbf b_{3,6}),\qquad
 g_{3,3}=-4\Gamma(\mathbf b_{3,3}).
\end{equation*}
Here the direct and exchange terms enter the same channel. By
\cref{eq:even_rpa_projection}, their sum is
$4\Gamma(\mathbf b)\phi^r(\kv)\phi^{r*}(\kv')$.
The extra factor of two is absorbed into $g_{3,6}$ and $g_{3,3}$, so the
corresponding 3NN blocks retain a diagonal form. The onsite convention remains
$g_0=-2\Gamma(\mathbf0)$, since there is only one zero-displacement term,
not a distinct pair of displacements $\pm\mathbf b$.

The onsite and 3NN blocks are diagonal, whereas every inter-sublattice
reversal pair forms a $J_2$ block. Each $J_2$ has a nonzero eigenvector
$(1,1)^T/\sqrt2$ with eigenvalue $2$ and an odd eigenvector
$(1,-1)^T/\sqrt2$ with eigenvalue zero. After the odd reversal combinations
are removed, the interacting even sector is 24-dimensional:
\begin{equation}
 \mathcal H_{\mathrm{even}}
 =6A_1\oplus2A_2\oplus8E_2.
 \label{eq:4nn_irrep_content}
\end{equation}
The extra $A_1\oplus E_2$ is precisely the decomposition of the three onsite
sublattice channels. The details of the symmetry analysis are in \cref{apx:k-space-matrices}.

\subsection{Pair susceptibility and T-matrix through fourth-nearest neighbors}
We now derive the analogue of the NN pair susceptibility in the main text for
the complete onsite-through-4NN channel space. Let
$K=(i\omega_n,\kv)$ and $Q=(i\Omega_m,\q)$. We use the convention $\sum_K\equiv T\sum_{n,\kv}$. 
The bare $G_0G_0$ pair susceptibility for an incoming Cooper pair in channel $s$ and an outgoing pair in 
channel $r$ is
\begin{equation}
 \boxed{
 \chi_0^{rs}(Q)
 =\sum_K G_0^{r_1s_1}(K)
 G_0^{r_2s_2}(Q-K)
 \phi^r(\kv-\qt)\phi^{s*}(\kv-\qt).}
 \label{eq:raw_4nn_pair_susceptibility}
\end{equation}
Thus, $r_i$ and $s_i$ select only the corresponding sublattice matrix elements
of the two Green functions; the neighbor channel and displacement enter through
the channel labels and their form factors.
Because the interaction is separable in channel space, its T-matrix is 
\begin{align}
 \mathbf t_0(Q)
 &=-\mathcal Z-\mathcal Z\chi_0(Q)\mathcal Z
 -\mathcal Z\chi_0(Q)\mathcal Z\chi_0(Q)\mathcal Z-\cdots
 \nonumber\\
 &=-\mathcal Z\,[I-\chi_0(Q)\mathcal Z]^{-1}
 =-[I-\mathcal Z\chi_0(Q)]^{-1}\mathcal Z.
 \label{eq:raw_4nn_t_matrix}
\end{align}
The order of the matrices in this equation is essential because $\chi_0$ and
$\mathcal Z$ need not commute. Equation~\eqref{eq:raw_4nn_t_matrix} is well
defined both in the reversal-odd null space of $\mathcal Z$ and when one of
the channel couplings vanishes.

The projection is the same as in the NN derivation of the main text.  For
each inter-sublattice reversal pair $(r,\bar r)$, define the normalized even
and odd vectors
\begin{equation}
 \ket{[r]}_\pm=\frac{\mathbf e_r\pm\mathbf e_{\bar r}}{\sqrt2},
 \qquad
 J_2=2\ket{[r]}_+\!\bra{[r]}_+,
 \qquad J_2\ket{[r]}_-=0.
 \label{eq:active_channel_isometry}
\end{equation}
Thus, an inter-sublattice block $g_n J_2$ has eigenvalues $2g_n$ and $0$.
The odd vector cannot produce a Cooper instability and is discarded. Onsite and
same-sublattice 3NN channels are already one-dimensional blocks, with vectors
$\mathbf e_r$ and eigenvalues $g_0$, $g_{3,6}$, or $g_{3,3}$.

Let $\mathcal U$ collect all 24 normalized vectors with nonzero interaction:
the three onsite vectors, the even NN, NNN, and 4NN vectors, and the nine 3NN
vectors.  In the basis consisting of these active vectors followed by the 12
discarded odd vectors,
\begin{align}
 \mathcal Z&\sim\mathcal G_{\mathrm{active}}\oplus0_{12},
 &\mathcal U^\dagger\mathcal U&=I_{24},
 \nonumber\\
 \mathcal G_{\mathrm{active}}
 &=\operatorname{diag}\!\left(
 g_0I_3,2g_1I_3,2g_2I_3,
 g_{3,6}I_6,g_{3,3}I_3,2g_4I_6\right).
 \label{eq:active_4nn_couplings}
\end{align}
Equivalently,
$\mathcal U^\dagger\mathcal Z\mathcal U=\mathcal G_{\mathrm{active}}$.
For NN only, this becomes
$\mathcal Z_{\mathrm{NN}}\sim2g_1I_3\oplus0_3$, exactly as in the main text.

The susceptibility and $T$-matrix in the interacting even sector are therefore
\begin{align}
 \chi_{0,\mathrm{active}}(Q)
 &=\mathcal U^\dagger\chi_0(Q)\mathcal U,
 \label{eq:active_4nn_susceptibility}\\
 \mathbf t_{0,\mathrm{active}}(Q)
 &=-\mathcal G_{\mathrm{active}}
 [I-\chi_{0,\mathrm{active}}(Q)
 \mathcal G_{\mathrm{active}}]^{-1},\nonumber\\
 \mathbf t_{0,\mathrm{active}}^{-1}(Q)
 &=-\mathcal G_{\mathrm{active}}^{-1}
 +\chi_{0,\mathrm{active}}(Q).
 \label{eq:active_4nn_t_matrix}
\end{align}
For two reversal-even inter-sublattice channels this projection reads
explicitly
\begin{align}
 \chi_{0,\mathrm{active}}^{[r][s]}(Q)
 =\frac12\big[&\chi_0^{rs}(Q)+\chi_0^{r\bar s}(Q)
 +\chi_0^{\bar r s}(Q)
 +\chi_0^{\bar r\bar s}(Q)\big].
 \label{eq:reversal_projected_4nn_chi}
\end{align}
The Cooper instability occurs when
\begin{equation}
 \boxed{
 \det\!\left[-\mathcal G_{\mathrm{active}}^{-1}
 +\chi_{0,\mathrm{active}}(0)\right]=0.}
 \label{eq:4nn_pole_condition}
\end{equation}
Although $\mathcal Z$ is block diagonal between real-space orbits,
$\chi_{0,\mathrm{active}}$ generally contains cross-orbit matrix elements.
At $Q=0$, $D_6$ symmetry forbids mixing between inequivalent irreducible
representations, but it permits mixing among the six copies of $A_1$, the two
copies of $A_2$, and the eight copies of $E_2$ in
\cref{eq:4nn_irrep_content}. The $E_2$ eigenvalues remain twofold degenerate.
Thus, for unequal channel couplings, the pole must be found from the matrix
condition~\cref{eq:4nn_pole_condition}, rather than from the largest
eigenvalue of $\chi_0$ alone.

The NN result of the main text is recovered by first restricting all matrices
to the reversal-even NN subspace. This subspace is three-dimensional; the
other channels are omitted before taking the inverse. In the NN block,
\begin{equation}
 \mathcal G_{\mathrm{NN}}=2g_1I_3,
 \qquad
 \mathbf t_{0,\mathrm{NN}}^{-1}(Q)
 =-\frac{1}{2g_1}I_3+\chi_{0,\mathrm{NN}}(Q),
 \label{eq:nn_limit_of_4nn_chi}
\end{equation}
which is precisely the main-paper expression after identifying $g_1=g$.
For the dressed $G_0G$ susceptibility used in the pair-fluctuation theory,
one replaces one free propagator in
\cref{eq:raw_4nn_pair_susceptibility} by the dressed Green function; the
channel projection and pole construction are unchanged.

\subsection{Numerical validation of the nearest-neighbor truncation}
\label{apx:nn-truncation-validation}
We now compare the onsite-through-4NN calculation directly with the NN
truncation used in the main text.  Both calculations use $U/t=3$,
$T/t=10^{-3}$, and the same $10^5$-point momentum mesh.  After restricting
to the active channel space in \cref{eq:active_4nn_couplings}, let
$\alpha\in\{A_1,A_2,E_2\}$ label the irrep and let $\nu$ label the modes
within that irrep.  The pairing modes obey
\begin{equation}
 \boxed{\mathcal G_{\mathrm{active}}
 \chi_{0,\mathrm{active}}(0)\hat\Delta_{\alpha\nu}
 =\lambda_{\alpha\nu}\hat\Delta_{\alpha\nu}.}
 \label{eq:pairing_eigenproblem}
\end{equation}
We solve this equation in each exact symmetry sector and select
$\lambda_{\max}=\max_{\alpha,\nu}\lambda_{\alpha\nu}$.  The corresponding
normalized vector $\hat\Delta_{\alpha\nu}$ is the leading order parameter,
and the pairing pole is reached when $\lambda_{\max}=1$.  The NN reference is
obtained by omitting all non-NN
rows and columns in the same eigenvalue problem, as required by
\cref{eq:nn_limit_of_4nn_chi}.

For a fixed irrep $\alpha$, let $\hat\Delta_{x,\alpha,r}$ be the $r$th
channel component of its normalized order parameter in the calculation
$x\in\{\mathrm{full},\mathrm{NN}\}$.  Thus $\alpha$ always labels the irrep.
The squared overlap is
\begin{equation}
 \mathcal O_{\mathrm{NN}}^{(\alpha)}
 =\left|\sum_{r=1}^{24}
 \bigl(\hat\Delta_{\mathrm{full},\alpha,r}\bigr)^*
 \hat\Delta_{\mathrm{NN},\alpha,r}\right|^2,
 \qquad 0\leq \mathcal O_{\mathrm{NN}}^{(\alpha)}\leq1.
 \label{eq:nn_vector_overlap}
\end{equation}
Each term contracts the same channel component $r$ of the full and NN order
parameters. Hence, $\mathcal O_{\mathrm{NN}}^{(\alpha)}$ measures the overlap between the NN-truncated and full through-4NN order parameters for a chosen irrep $\alpha$. For $E_2$, we first align the two doublet bases and report the
average of this overlap over the two order parameters.  The weight carried by
channel family $n$ is likewise
\begin{equation}
 w_n^{(\alpha)}=\sum_{r\in n}
 \left|\hat\Delta_{\mathrm{full},\alpha,r}\right|^2,
 \qquad \sum_n w_n^{(\alpha)}=1.
 \label{eq:leading_shell_weight}
\end{equation}
For $E_2$, the plotted channel weight is again averaged over the two aligned
order parameters.
In the figure below, the superscript $\alpha$ is suppressed because each
panel refers to a single leading irrep.

\begin{figure}[H]
 \centering
 \includegraphics[width=\linewidth]{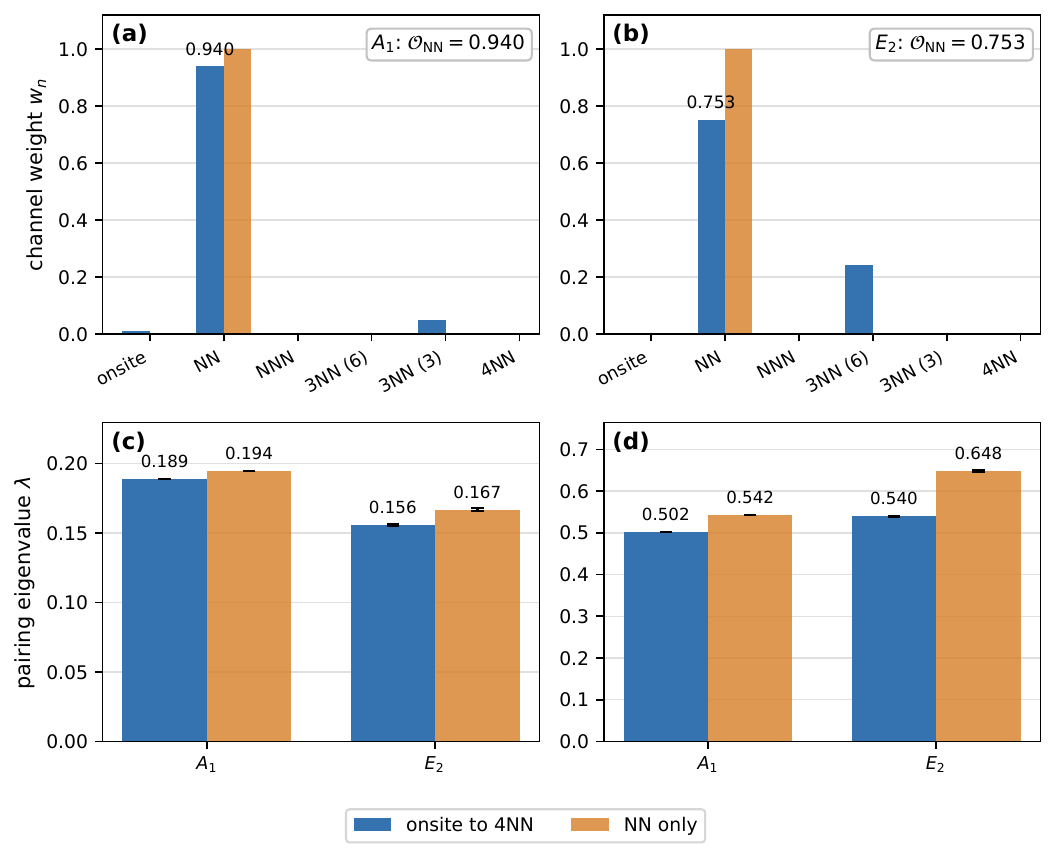}
 \caption{Validation of the NN truncation.  The left panels use
 $\mu/t=-0.6$, and the right panels use $\mu/t=+0.6$.  Panels (a) and (b)
 show the channel weights of the leading full-channel order parameters on a
 linear scale; the NN-only reference has unit NN weight.  Panels (c) and (d) compare the
 $A_1$ and mean $E_2$ eigenvalues of \cref{eq:pairing_eigenproblem}.  The small
 error bars span the two numerically split $E_2$ partners.}
 \label{fig:nn-truncation-overlap}
\end{figure}

At $\mu/t=-0.6$, the leading symmetry is $A_1$ in both calculations and the
full eigenvalue is reduced by $2.78\%$. The $93.95\%$ overlap and small
eigenvalue change support the NN approximation at this parameter point. At
$\mu/t=+0.6$, the NN-only and full calculations both place $E_2$ above
$A_1$. The NN channel remains dominant, but the $24.06\%$ weight in the
sixfold 3NN channel shows that the longer-range component is appreciable.
Including all channels reduces the mean $E_2$ eigenvalue by $16.65\%$.
Thus the NN truncation captures the leading irrep and the dominant NN
component at this parameter point, but is not a quantitatively precise
description of the full order parameter or the pairing strength.
Panels (c) and (d) of~\cref{fig:nn-truncation-overlap} show that the leading
instability remains unchanged when all interactions through 4NN are included.
Nevertheless, the appreciable change in the order-parameter profile motivates
retaining all channels through 4NN when determining the ground-state energy for
$\mu>0$ in the main text.

\section{Momentum-space pairing matrices through fourth-nearest neighbors}
\label{apx:k-space-matrices}
Here we calculate the representations of the pairing matrices in the onsite,
NN, NNN, 3NN, and 4NN channels.

\begingroup
\footnotesize
\newcommand{\KSMHeading}[1]{\subsection*{#1}}

\KSMHeading{Sublattice vectors and form factors}
Following Fig.~1(a) of the main text, the three directed sublattice vectors are
\begin{equation*}
 \mathbf a_1=\left(\frac14,\frac{\sqrt3}{4}\right),\qquad
 \mathbf a_2=\left(\frac12,0\right),\qquad
 \mathbf a_3=\left(-\frac14,\frac{\sqrt3}{4}\right),
 \qquad k_i=\mathbf k\cdot\mathbf a_i.
\end{equation*}
Thus $\mathbf a_1$ points from $C$ to $B$, $\mathbf a_2$ from $C$ to
$A$, and $\mathbf a_3$ from $A$ to $B$. These are the sublattice bond
vectors of the main text, not primitive Bravais vectors. We define
\begin{equation*}
\begin{alignedat}{2}
c^{(1)}_i&=\cos k_i\quad(i=1,2,3),\qquad&
\eta_i&=\cos(2k_i)\quad(i=1,2,3),\\
c^{(2)}_3&=\cos[\mathbf k\cdot(\mathbf a_1+\mathbf a_2)],&
c^{(2)}_2&=\cos[\mathbf k\cdot(\mathbf a_1+\mathbf a_3)],\\
c^{(2)}_1&=\cos[\mathbf k\cdot(\mathbf a_3-\mathbf a_2)],&
u_3&=\cos\!\left[\mathbf k\cdot\left(-\frac54,\frac{\sqrt3}{4}\right)\right],\\
v_3&=\cos\!\left[\mathbf k\cdot\left(\frac14,\frac{3\sqrt3}{4}\right)\right],&
u_2&=\cos\!\left[\mathbf k\cdot\left(1,\frac{\sqrt3}{2}\right)\right],\\
v_2&=\cos\!\left[\mathbf k\cdot\left(1,-\frac{\sqrt3}{2}\right)\right],&
u_1&=\cos\!\left[\mathbf k\cdot\left(\frac14,-\frac{3\sqrt3}{4}\right)\right],\\
v_1&=\cos\!\left[\mathbf k\cdot\left(-\frac54,-\frac{\sqrt3}{4}\right)\right].&
\end{alignedat}
\end{equation*}

Here $A_1$ is the symmetric $s$-wave representation, $A_2$ is odd under
reflection, and $E_2$ is the two-component $d$-wave representation.  The
labels $a$ and $b$ distinguish two copies of the same $E_2$ representation.

\KSMHeading{Onsite}
The momentum-independent onsite pairing space decomposes as $A_1\oplus E_2$.
$A_1$ has equal amplitude on $A$, $B$, and $C$, while $E_2$ has unequal
amplitudes on the three sublattices.
\begin{equation*}
\begin{alignedat}{2}
\phi^{\mathrm{onsite}}_{A_1}(\mathbf k)
&=\frac{1}{\sqrt3}\begin{pmatrix}1&0&0\\0&1&0\\0&0&1\end{pmatrix},\\[6pt]
\phi^{\mathrm{onsite}}_{E_2^{(1)}}(\mathbf k)
&=\frac{1}{\sqrt2}\begin{pmatrix}1&0&0\\0&0&0\\0&0&-1\end{pmatrix},\qquad&
\phi^{\mathrm{onsite}}_{E_2^{(2)}}(\mathbf k)
&=\frac{1}{\sqrt6}\begin{pmatrix}-1&0&0\\0&2&0\\0&0&-1\end{pmatrix}.
\end{alignedat}
\end{equation*}

\KSMHeading{NN}
The NN bonds decompose as $A_1\oplus E_2$.  $A_1$ has equal weight on all NN
bonds, while $E_2$ describes the two $d$-wave bond patterns.
\begin{equation*}
\phi^{\mathrm{NN}}_{A_1}(\mathbf k)
=\frac{1}{\sqrt6}\begin{pmatrix}0&c^{(1)}_3&c^{(1)}_2\\c^{(1)}_3&0&c^{(1)}_1\\c^{(1)}_2&c^{(1)}_1&0\end{pmatrix}.
\end{equation*}
\begin{equation*}
\phi^{\mathrm{NN}}_{E_2^{(1)}}(\mathbf k)
=\frac12\begin{pmatrix}0&c^{(1)}_3&0\\c^{(1)}_3&0&-c^{(1)}_1\\0&-c^{(1)}_1&0\end{pmatrix}.
\end{equation*}
\begin{equation*}
\phi^{\mathrm{NN}}_{E_2^{(2)}}(\mathbf k)
=\frac{1}{\sqrt{12}}\begin{pmatrix}0&-c^{(1)}_3&2c^{(1)}_2\\-c^{(1)}_3&0&-c^{(1)}_1\\2c^{(1)}_2&-c^{(1)}_1&0\end{pmatrix}.
\end{equation*}

\KSMHeading{NNN}
The NNN bonds also decompose as $A_1\oplus E_2$, with one symmetric pattern
and two $d$-wave patterns.
\begin{equation*}
\phi^{\mathrm{NNN}}_{A_1}(\mathbf k)
=\frac{1}{\sqrt6}\begin{pmatrix}0&c^{(2)}_3&c^{(2)}_2\\c^{(2)}_3&0&c^{(2)}_1\\c^{(2)}_2&c^{(2)}_1&0\end{pmatrix}.
\end{equation*}
\begin{equation*}
\phi^{\mathrm{NNN}}_{E_2^{(1)}}(\mathbf k)
=\frac12\begin{pmatrix}0&c^{(2)}_3&0\\c^{(2)}_3&0&-c^{(2)}_1\\0&-c^{(2)}_1&0\end{pmatrix}.
\end{equation*}
\begin{equation*}
\phi^{\mathrm{NNN}}_{E_2^{(2)}}(\mathbf k)
=\frac{1}{\sqrt{12}}\begin{pmatrix}0&-c^{(2)}_3&2c^{(2)}_2\\-c^{(2)}_3&0&-c^{(2)}_1\\2c^{(2)}_2&-c^{(2)}_1&0\end{pmatrix}.
\end{equation*}

\KSMHeading{3NN}
The 3NN bonds connect equal sublattices and form two sets.  The six-bond set
decomposes as $A_1\oplus A_2\oplus E_2\oplus E_2$, while the three-bond set
decomposes as $A_1\oplus E_2$.
\begin{equation*}
\phi^{\mathrm{3NN}}_{A_{1,6}}(\mathbf k)
=\frac{1}{\sqrt6}\begin{pmatrix}\eta_2+\eta_3&0&0\\0&\eta_1+\eta_3&0\\0&0&\eta_1+\eta_2\end{pmatrix}.
\end{equation*}
\begin{equation*}
\phi^{\mathrm{3NN}}_{A_{2,6}}(\mathbf k)
=\frac{1}{\sqrt6}\begin{pmatrix}\eta_2-\eta_3&0&0\\0&-\eta_1+\eta_3&0\\0&0&\eta_1-\eta_2\end{pmatrix}.
\end{equation*}
\begin{equation*}
\phi^{\mathrm{3NN}}_{E_{2,6a}^{(1)}}(\mathbf k)
=\frac12\begin{pmatrix}\eta_2-\eta_3&0&0\\0&-\eta_3&0\\0&0&\eta_2\end{pmatrix}.
\end{equation*}
\begin{equation*}
\phi^{\mathrm{3NN}}_{E_{2,6a}^{(2)}}(\mathbf k)
=\frac{1}{\sqrt{12}}\begin{pmatrix}-\eta_2-\eta_3&0&0\\0&2\eta_1-\eta_3&0\\0&0&2\eta_1-\eta_2\end{pmatrix}.
\end{equation*}
\begin{equation*}
\phi^{\mathrm{3NN}}_{E_{2,6b}^{(1)}}(\mathbf k)
=\frac12\begin{pmatrix}\eta_2+\eta_3&0&0\\0&-\eta_3&0\\0&0&-\eta_2\end{pmatrix}.
\end{equation*}
\begin{equation*}
\phi^{\mathrm{3NN}}_{E_{2,6b}^{(2)}}(\mathbf k)
=\frac{1}{\sqrt{12}}\begin{pmatrix}-\eta_2+\eta_3&0&0\\0&-2\eta_1-\eta_3&0\\0&0&2\eta_1+\eta_2\end{pmatrix}.
\end{equation*}
\begin{equation*}
\phi^{\mathrm{3NN}}_{A_{1,3}}(\mathbf k)
=\frac{1}{\sqrt3}\begin{pmatrix}\eta_1&0&0\\0&\eta_2&0\\0&0&\eta_3\end{pmatrix}.
\end{equation*}
\begin{equation*}
\phi^{\mathrm{3NN}}_{E_{2,3}^{(1)}}(\mathbf k)
=\frac{1}{\sqrt2}\begin{pmatrix}\eta_1&0&0\\0&0&0\\0&0&-\eta_3\end{pmatrix}.
\end{equation*}
\begin{equation*}
\phi^{\mathrm{3NN}}_{E_{2,3}^{(2)}}(\mathbf k)
=\frac{1}{\sqrt6}\begin{pmatrix}-\eta_1&0&0\\0&2\eta_2&0\\0&0&-\eta_3\end{pmatrix}.
\end{equation*}

\KSMHeading{4NN}
The 4NN bonds decompose as $A_1\oplus A_2\oplus E_2\oplus E_2$.  The sums
$u_i+v_i$ give $A_1$ and one $E_2$ doublet, while the differences $u_i-v_i$
give $A_2$ and the other $E_2$ doublet.
\begin{equation*}
\phi^{\mathrm{4NN}}_{A_1}(\mathbf k)
=\frac{1}{\sqrt{12}}\begin{pmatrix}0&u_3+v_3&u_2+v_2\\u_3+v_3&0&u_1+v_1\\u_2+v_2&u_1+v_1&0\end{pmatrix}.
\end{equation*}
\begin{equation*}
\phi^{\mathrm{4NN}}_{A_2}(\mathbf k)
=\frac{1}{\sqrt{12}}\begin{pmatrix}0&u_3-v_3&u_2-v_2\\u_3-v_3&0&u_1-v_1\\u_2-v_2&u_1-v_1&0\end{pmatrix}.
\end{equation*}
\begin{equation*}
\phi^{\mathrm{4NN}}_{E_{2,a}^{(1)}}(\mathbf k)
=\frac{1}{\sqrt8}\begin{pmatrix}0&u_3+v_3&0\\u_3+v_3&0&-u_1-v_1\\0&-u_1-v_1&0\end{pmatrix}.
\end{equation*}
\begin{equation*}
\phi^{\mathrm{4NN}}_{E_{2,a}^{(2)}}(\mathbf k)
=\frac{1}{\sqrt{24}}\begin{pmatrix}0&-u_3-v_3&2u_2+2v_2\\-u_3-v_3&0&-u_1-v_1\\2u_2+2v_2&-u_1-v_1&0\end{pmatrix}.
\end{equation*}
\begin{equation*}
\phi^{\mathrm{4NN}}_{E_{2,b}^{(1)}}(\mathbf k)
=\frac{1}{\sqrt8}\begin{pmatrix}0&u_3-v_3&0\\u_3-v_3&0&-u_1+v_1\\0&-u_1+v_1&0\end{pmatrix}.
\end{equation*}
\begin{equation*}
\phi^{\mathrm{4NN}}_{E_{2,b}^{(2)}}(\mathbf k)
=\frac{1}{\sqrt{24}}\begin{pmatrix}0&-u_3+v_3&2u_2-2v_2\\-u_3+v_3&0&-u_1+v_1\\2u_2-2v_2&-u_1+v_1&0\end{pmatrix}.
\end{equation*}
\endgroup

\section{Symmetry of the order parameter in the NN truncation}
For the NN truncation used in the main paper, the order parameter lies in the space
\begin{equation}
    \mathcal H=\langle\  \ket{\Gamma_1},\ket{\Gamma_2},\ket{\Gamma_3}\ \rangle=A_1\oplus E_2 .
\end{equation}
$A_1$ corresponds to the $s$-wave symmetry on NN bonds, whereas $E_2$ comprises the two $d$-wave components on NN bonds. They are defined in bond space as
\begin{equation}
\ket{s}=\frac{1}{\sqrt 6}(\ket{\Gamma_1}+\ket{\Gamma_2}+\ket{\Gamma_3}),
\end{equation}
\begin{equation}
\ket{d_{x^2-y^2}}=\frac{1}{\sqrt 12}(-\ket{\Gamma_1}-\ket{\Gamma_2}+2\ket{\Gamma_3}),
\end{equation}
\begin{equation}
\ket{d_{xy}}=\frac{1}{2}(\ket{\Gamma_1}-\ket{\Gamma_2}).
\end{equation}
In sublattice space these order parameters are
$\phi^s_{\kv}=\phi^{\mathrm{NN}}_{A_1}(\kv)$,
$\phi^{d_{xy}}_{\kv}=\phi^{\mathrm{NN}}_{E_2^{(1)}}(\kv)$, and
$\phi^{d_{x^2-y^2}}_{\kv}=\phi^{\mathrm{NN}}_{E_2^{(2)}}(\kv)$, as listed
in~\cref{apx:k-space-matrices}. Notice that $\phi^s_\kv$ is proportional to
the hopping matrix $H_0$.

\section{Expansion of the T-matrix for the extended \texorpdfstring{$s$}{s}-wave state}\label{apx:s-wave}
The pairing susceptibility for the extended $s$-wave state is
\begin{align}
    \bra{s}\chi(Q)\ket{s}=&\sum_{K}G_0^m( Q-K)\phi^{s,\alpha}_{\kv-\qt} G^n( K)\phi^{s,\gamma}_{\kv-\qt}\bra{\gamma_{\kv-\qt}}\ket{m_{\kv-\q}}\nonumber\\
    &\bra{m_{\kv-\q}}\ket{\alpha_{\kv-\qt}}\bra{\alpha_{\kv-\qt}}\ket{n_{\kv}}\bra{n_{\kv}}\ket{\gamma_{\kv-\qt}}
\end{align}
where $m$, $n$, $\alpha$, and $\gamma$ are band indices, and 
$\ket{n_{\kv}}$ is a Bloch-band wavefunction. Because $\phi^s$ is proportional to $H_0$, the two matrices have the same eigenvectors. The quantity $\phi^{s,\alpha}$ is the eigenvalue of $\phi^s$ in band $\alpha$.
\par The frequency derivative is
\begin{align}
    a_0=&\frac{\partial}{\partial\Omega}\bra s  \chi(Q)\ket s|_{Q=0}\nonumber\\
    =&\frac{1}{2\Delta_{\text{pg}}^2}\big[n-2\sum_{\kv m} f(\xi^m_\kv)\big]
\end{align}
where $\xi^m_{\kv}=\epsilon^m_\kv-\mu$. The momentum derivative is
\begin{align}
    c^{ij}=-\frac{\partial^2}{\partial q_i\partial q_j}\bra s  \chi(Q)\ket s|_{Q=0},
\end{align}

{\small
\begin{align}
    c^{ij}_{\text{conv}}=&-\sum_{K,m}\frac{\partial^2}{\partial q_i\partial q_j} G_0^m(Q-K)G^m(K)(\phi_{\kv-\qt}^{s,m})^2\nonumber\\
    =&\sum_{\kv,m}\frac{1}{6}\bigg[[1-2f(\xi_m)]\frac{\Delta_m^2 E_m\epsilon_m+2 E_m \xi_m \epsilon_m^2}{4\Delta_m^4E_m t^2}-[1-2f(E_m)]\frac{\Delta_m^4+4E_m^2\epsilon_m^2+4\Delta_m^2\epsilon_m\xi_m+4\epsilon_m^2\xi_m^2}{16\Delta_m^4 E_m t^2}\nonumber\\
    &-f'(\xi_m)\frac{\epsilon_m^2}{2\Delta_m^2 t^2}\bigg]\partial^i\epsilon_m\partial^j\epsilon_m+\frac{1}{6}\bigg[[1-2f(\xi_m)]\frac{\epsilon_m^2}{8\Delta_m^2 t^2}-[1-2f(E_m)]\frac{\epsilon_m(\Delta_m^2+2\xi_m\epsilon_m)}{16E_m\Delta_m^2t^2}\bigg]\nonumber\\
    &\times\partial^i\partial^j\epsilon_m.
\end{align}
}
Here $G_0^m$ is the Green's function for band $m$. The quasiparticle dispersion in band $m$ is $E_m=\sqrt{\xi_m^2+\Delta_m^2}$, where $\Delta_{m,\kv}=\Delta\phi^{s,m}_\kv$.
\par For the geometric part, we define $A^i_{mn}\equiv \braket{n}{\partial^i m}$ and $M^{ij}_{mn}\equiv \frac{1}{2}[\braket{\partial^i m}{\partial^j n}+(i\leftrightarrow j)]$. Using these definitions, we write the geometric part as
\begin{align}
    c^{ij}_{geom}=&A^i_{mn}A^j_{nm}\sum_K\big[\frac{1}{2}G_0^m(-K)G^n(K)(\phi^m+\phi^n)^2\nonumber\\
    &-G_0^m(-K)G^m(K)\phi^m\phi^n\big]\nonumber\\
    &+\sum_K G_0^m(-K)G^m(K)\phi^m\phi^m M^{ij}_{mm}.
\end{align}
Here $n$ and $m$ are summed over all bands. In the BCS limit, the contribution from the band that crosses the Fermi surface dominates. Denoting this band by $\tilde m$, the geometric part reduces to
\begin{align}
    c^{ij}_{geom} \sim& \sum_K G_0^{\tilde m}(-K)G^{\tilde m}(K)\phi^{\tilde m}\phi^{\tilde m} (M^{ij}_{\tilde m\tilde m}+A^i_{\tilde m\tilde m}A^j_{\tilde m\tilde m})\nonumber\\
    =&\frac{1}{2}\sum_{K}G_0^{\tilde m}(-K)G^{\tilde m}(K)\phi^{\tilde m}\phi^{\tilde m} g_{\tilde m}^{ij}
\end{align}
which is positive definite.

\section{Expansion of the T-matrix for the \texorpdfstring{$d_{x^2-y^2}$}{dx2y2}-wave state}\label{apx:d-wave}
For the $d_{x^2-y^2}$ symmetry (or $E_2^{(2)}$), the matrices in the pair susceptibility cannot be diagonalized simultaneously:
\begin{align}
    \bra{d_{x^2-y^2}}\chi(Q)\ket{d_{x^2-y^2}}=&\sum_K \mathrm{Tr} \big(\mathcal G_0(Q-K)\phi^{d_{x^2-y^2}}_{\kv-\qt} \mathcal G(K) \phi^{d_{x^2-y^2}}_{\kv-\qt}\big)
\end{align}
The BdG Hamiltonian is
\begin{align}
    \mathcal H_\kv=\begin{pmatrix}
        \mathcal H_0(\kv) & -\Delta_{\text{pg}}\phi^{d_{x^2-y^2}}_\kv\\
        -\Delta_{\text{pg}}\phi^{d_{x^2-y^2}}_\kv & -\mathcal H_0(-\kv)
    \end{pmatrix}\ .
\end{align}
\begin{align}
    \frac{1}{i\omega-\mathcal H_{\kv}}=\begin{pmatrix}
         G(K) & F^\dag(K)\\
         F(K) & -G(-K)
    \end{pmatrix}
\end{align}
The normal Green's function can therefore be written as
\begin{equation}
    G(K)=\sum_{n_+}\frac{1}{i\omega-E^{n_+}_\kv}\ket{n_{+,\kv}}\bra{n_{+,\kv}}.
\end{equation}
Here $n_+$ runs from 1 to 6, and $\ket{n_{+,\kv}}$ denotes the three-component particle-sector projection of the corresponding six-component BdG eigenvector. The pairing susceptibility is
\begin{align}   \bra{d_{x^2-y^2}}\chi(Q)\ket{d_{x^2-y^2}}
    =&\sum_\kv\sum_{m,n_+} \frac{1-f(\xi^m_{\q-\kv})-f(E^{n_+}_\kv)}{E^{n_+}_\kv+\xi^m_{\q-\kv}-i\Omega}\nonumber\\
    &|\bra{m_{\q-\kv}}\phi^{d_{x^2-y^2}}_{\kv-\qt}\ket{n_{+,\kv}}|^2.
\end{align}
For the $d_{x^2-y^2}$ state, we cannot decompose the derivatives into simple geometric and conventional parts, so we evaluate them numerically.